\documentclass[12pt]{article}
\usepackage{authblk}
\usepackage{graphicx} % Required for inserting images
\usepackage[margin=3cm]{geometry}
\usepackage{setspace}
\usepackage{newtxtext,newtxmath}
\usepackage{booktabs}
\usepackage[numbers,square,sort&compress]{natbib}
\usepackage[colorlinks=true,citecolor=blue,linkcolor=blue,urlcolor=blue]{hyperref}
\newcommand{\aj}{Astron. J.}   % Astronomical Journal
\newcommand{\apj}{Astrophys. J.}   % Astrophysical Journal
\newcommand{\apjl}{Astrophys. J. Lett.}   % Astrophysical Journal, Letters
\newcommand{\apjs}{Astrophys. J. Suppl. Ser.}   % Astrophysical Journal, Supplement
\newcommand{\aap}{Astron. Astrophys.}   % Astronomy and Astrophysics
\newcommand{\aaps}{Astron. Astrophys. Suppl.}
\newcommand{\araa}{Annu. Rev. Astron. Astrophys.}   % Annual Review of Astron and Astrophys
\newcommand{\nat}{Nature} % Nature
\newcommand{\mnras}{Mon. Not. R. Astron. Soc.}   % Monthly Notices of the RAS
\newcommand{\pasa}{Publ. Astron. Soc. Aust.}   % Publications of the Astron. Soc. of Australia
\newcommand{\prl}{Phys. Rev. Lett.}   % Physical Review Letters
\newcommand{\pasp}{Publ. Astron. Soc. Pac.}   % Publications of the Astron. Soc. of the Pacific
\newcommand{\na}{New Astron.}   % New Astronomy
\title{Outer Lagrangian point mass loss is a crucial but underappreciated process in massive binary evolution}

\author[1*]{Zepei Xing}
\author[1,2,3]{Vicky Kalogera}
\author[4,5]{Jeff Andrews}
\author[6,7]{Max Briel}
\author[4]{Abhishek Chattaraj}
\author[1,3]{Seth Gossage}
\author[1,3,8]{Philipp M. Srivastava}

\affil[1]{Center for Interdisciplinary Exploration and Research in Astrophysics (CIERA), Northwestern University, 1800 Sherman Ave, Evanston, IL 60201, USA}
\affil[2]{Department of Physics and Astronomy, Northwestern University, 2145 Sheridan Road, Evanston, IL 60208, USA}
\affil[3]{NSF-Simons AI Institute for the Sky (SkAI), 172 E. Chestnut St., Chicago, IL 60611, USA}
\affil[4]{Department of Physics, University of Florida, 2001 Museum Rd, Gainesville, FL 32611, USA}
\affil[5]{Institute for Fundamental Theory, 2001 Museum Rd, Gainesville, FL 32611, USA}
\affil[6]{Département d’Astronomie, Université de Genève, Chemin Pegasi 51, CH-1290 Versoix, Switzerland}
\affil[7]{Gravitational Wave Science Center (GWSC), Université de Genève, CH-1211 Geneva, Switzerland}
\affil[8]{Department of Electrical and Computer Engineering, Northwestern University, 2145 Sheridan Road, Evanston, IL 60208, USA}
\affil[*]{Correspondence Author; E-mail: Zepei.Xing1@northwestern.edu}

\date{October 2026}

\begin{document}

\maketitle
\begin{abstract}
\noindent
Two observational puzzles challenge our understanding of massive binary evolution: the scarcity of long-period Wolf–Rayet (WR) binaries and the higher component masses of observed wind-fed black hole high-mass X-ray binaries (BH-HMXBs) compared with model predictions. Both populations can represent stages in gravitational-wave source formation, with mass transfer between massive stars playing a central role in shaping their evolution. Here, we incorporate mass loss through the outer Lagrangian point (L2), with the mass-loss fraction set by a physically motivated model of disk--stream interactions, into detailed binary simulations. Using extensive model grids and binary population synthesis, we investigate its effects on both WR binaries and BH-HMXBs at solar metallicity. We find that L2 mass loss with reduced main-sequence winds can drive unstable mass transfer or rapidly shrink binary orbits during stable mass transfer, suppressing long-period WR binaries. In BH binaries, more frequent unstable mass transfer reduces the number of post-Roche-lobe-overflow HMXBs with low-mass black holes and companions, thereby alleviating the discrepancy with the observed component masses of Cygnus X-1. Our results suggest that L2 mass loss is a critical ingredient in massive binary evolution, one that requires a physically motivated, self-consistent treatment.

\end{abstract}

\section*{Main}\label{sec1}

Massive stars are a vital component of our Universe, and their evolution is strongly shaped by interactions with close binary companions \cite{2012Sci...337..444S,2025NatAs...9.1337S}. Massive stars and their binary products, such as Wolf–Rayet (WR) stars \cite{2007ARA&A..45..177C}, WR and O-type star binaries, and high mass X-ray binaries (HMXBs) \cite{2006csxs.book..623T,2013ApJ...776L..31F}, play a crucial role in the chemical enrichment and energetic feedback of galaxies \cite{2013ARA&A..51..457N,2012MNRAS.421.3522H}. Additionally, they are responsible for a wide range of transient phenomena, from supernovae \cite{2003ApJ...591..288H} and gamma-ray bursts \cite{2003Natur.423..847H,2006ARA&A..44..507W,2014ARA&A..52...43B} to kilonovae and gravitational-wave (GW) events \cite{2016PhRvL.116m1103A,2017ApJ...848L..12A}.

Mass transfer is the central aspect of binary interaction that largely determines the evolutionary pathways and final fates of both components, yet its underlying physics, such as accretion efficiency, angular-momentum loss, and stability, remains highly uncertain \cite{2007A&A...467.1181D,2022LRR....25....1M,2023ApJ...958..138W}. These uncertainties limit our understanding of diverse binary populations, in particular double compact objects as an end product of binary evolution. Numerous studies have been performed to investigate their formation \cite[e.g.,][]{2016Natur.534..512B,2017NatCo...814906S,2021A&A...647A.153B,2021ApJ...922..110G,2022MNRAS.516.5737B,2022ApJ...938...45B,2024MNRAS.530.3706D,2024A&A...689A.305O}, but predictions remain sensitive to uncertain assumptions, and some key conclusions hinge on a single prescription related to mass transfer.

In addition to extensively used rapid binary population synthesis methods, detailed one-dimensional (1D) binary evolution models are increasingly employed, which have the advantage of self-consistently following the internal structure of stars. This is particularly important during mass transfer, since capturing the responses of the stars as a result of mass loss and accretion is essential for determining its stability. In general, detailed models tend to find mass transfer to be stable across a broad range of parameter space \cite{2015MNRAS.449.4415P,2017MNRAS.465.2092P,2020ApJ...899..132G,2023A&A...669A..45T}. Consequently, stable mass transfer has gained increasing attention as an important formation channel for GW sources \cite{2017MNRAS.468.5020I,2021A&A...650A.107M,2021ApJ...922..110G,2022ApJ...940..184V,2023MNRAS.520.5724B,2024A&A...689A.305O,2024A&A...681A..31P,2026NatAs.tmp..231X,2026A&A...710A.379B,2026A&A...706A.296K}.

Detailed 1D binary evolution models serve as a powerful tool for understanding binary systems. However, intrinsically multidimensional physical processes, such as those associated with accretion disks, are usually oversimplified or omitted. Analytical calculations have shown that the accretion disk can strongly affect mass transfer. One prominent effect, proposed by ref.\cite{2023MNRAS.519.1409L}, is that at high mass-transfer rates (a few $10^{-4}\,M_{\odot}\,\mathrm{yr}^{-1}$), the accretion disk becomes geometrically thick or advection-dominated near the stream-impact region, leading to mass loss through the outer Lagrangian (L2) point. 

This effect has since been investigated in follow-up hydrodynamical simulations \cite{2025ApJ...990..172S,2026PASP..138c4206S}. Mass loss through L2 has also been recognized in hydrodynamic simulations of unstable mass transfer \cite{2014ApJ...786...39N,2018ApJ...868..136M,2018ApJ...863....5M,2019MNRAS.484..631R,2020ApJ...895...29M,2020ApJ...893..106M}. 
Observationally, the Galactic microquasar system SS433 exhibits equatorial circumbinary outflowing material consistent with mass loss through L2 \cite{2008ApJ...678L..47B,2009MNRAS.397..849P,2010A&A...521A..81B,2018MNRAS.479.4844C,2019A&A...623A..47W}, while the infrared excess observed in nearby ultra-luminous X-ray sources can be explained by an equatorially concentrated circumbinary outflow \cite{2023MNRAS.519.1409L}. Several massive interacting binaries that are candidate progenitors of WR binaries also show evidence of thick accretion tori and circumbinary disks \cite{2007ApJ...667..505G,2011AJ....142..201R}.

The mass outflow through L2 during mass transfer can substantially alter predictions for the formation of double compact objects \cite{2022ApJ...940..184V,2024A&A...681A..31P,2026A&A...706A.296K}, as it shifts the boundaries of mass-transfer stability in mass ratio and orbital period, and modifies the orbital evolution of systems that undergo stable mass transfer. It is therefore essential to determine how often L2 outflow occurs in massive binaries and how it alter the picture of stable mass transfer. Within the framework of isolated binary evolution, massive binaries can evolve through WR binary and HMXB phases before forming double compact objects. Many of these systems are likely to have experienced stable mass transfer, so investigation of both of these populations provides a natural testing ground for L2 mass loss. In this study, instead of performing a parametrized study for L2 mass loss, we incorporate a physically motivated L2 mass loss mechanism with analytically calculated mass-loss fractions \cite{2023MNRAS.519.1409L} into detailed 1D binary evolution models. Then, we perform a combined population synthesis study of Galactic WR binaries and BH-HMXBs using the population synthesis code \texttt{POSYDON} \cite{2023ApJS..264...45F,2025ApJS..281....3A}, aiming to identify a consistent picture of L2 mass loss in massive binaries. In the following sections, we demonstrate that L2 mass loss from disks could be widespread in massive binaries and may provide a missing ingredient that naturally explains puzzling observational features of both populations that have challenged conventional models of binary evolution.

\section*{Results}\label{sec12}
\subsection*{Wolf-Rayet star binaries}

WR stars are massive, helium-rich stars that have optically thick winds and have lost their hydrogen-rich envelopes through stellar winds \cite{1975MSRSL...9..193C,2003A&A...404..975M} or mass transfer in binaries \cite{1980A&A....88..230V,1998NewA....3..443V,2001A&A...369..939W}. Previous studies of WR and O star binaries have suggested that their formation involves highly non-conservative mass transfer \cite{2005A&A...435.1013P,2016ApJ...833..108S,2025A&A...695A.117N}, in contrast to the more conservative mass transfer inferred for less massive systems, such as Be X-ray binaries \cite{2014ApJ...796...37S,2020MNRAS.498.4705V} and subdwarf+Be binaries \cite{2025ApJ...990L..51L,2025ApJ...987..210B,2026ApJ..1004...94X}. The growing observational sample of the WR and O star binaries has revealed some intriguing features in their population, most notably a lack of systems with intermediate or long orbital periods. In the Small Magellanic Cloud (SMC), all five confirmed WR and O star binaries have orbital periods below $20$ days \cite{2003MNRAS.338..360F,2016A&A...591A..22S}. A subsequent deep spectroscopic search found no evidence of companions above ${\sim}5\,M_{\odot}$ around the seven apparently single WR stars \cite{2024A&A...689A.157S}. Similarly, the WR and O star binaries in the Large Magellanic Cloud exhibit orbital periods less than $40$ days \cite{2019A&A...627A.151S}. In the Milky Way, the orbital-period distribution peaks below $10$ days, and extends to ${\sim}200$ days, with a handful of very wide systems at periods of several thousand days. Although the current Galactic sample is incomplete and inhomogeneous, it shows a clear paucity of systems with orbital periods between ${\sim}200$ and ${\sim}2000$ days, a range associated with case~B mass transfer. A recent study \cite{2025A&A...695A.117N} also suggests that post–case-B systems are underrepresented among the observed WR and O star binaries, either intrinsically or through severe selection effects. Ref.\cite{2024A&A...692A.109D} used the GRAVITY instrument at the Very Large Telescope Interferometer to search for WR star companions in the period range of ${\sim}10^{2}-10^{5}$ days and masses down to $\simeq 5\,M_{\odot}$ and still found a lack of long-period binaries in their sample of 39 WR stars. Compared to observations, detailed binary-evolution studies predict a substantial population of post-case-B systems at long orbital periods for massive binaries \cite{2020A&A...638A..39L,2025A&A...704A.218X,2026arXiv260905398B}. Ref.\cite{2026arXiv260905398B} proposed that partial envelope stripping for case~B mass transfer and weak winds at low metallicity can suppress the formation of long-period WR binaries, but this mechanism alone cannot fully account for the scarcity of them. Ref.\cite{2026A&A...712A.118X} proposed that massive primaries ($\gtrsim30-40\,M_{\odot}$) in sufficiently wide binaries ($\gtrsim40-60$ days) experience sudden LBV-like mass ejection at periastron instead of Roche lobe overflow (RLOF), which could reduce the number of long-period WR binaries formed through mass transfer in the SMC and account for the high eccentricity of the long-period Galactic system WR 140. However, most WR progenitors at solar metallicity are less massive and are expected to undergo RLOF, so this scenario does not explain the lack of long-period systems for them.

\begin{figure}[htbp]
    \centering
    \includegraphics[width=1\textwidth]{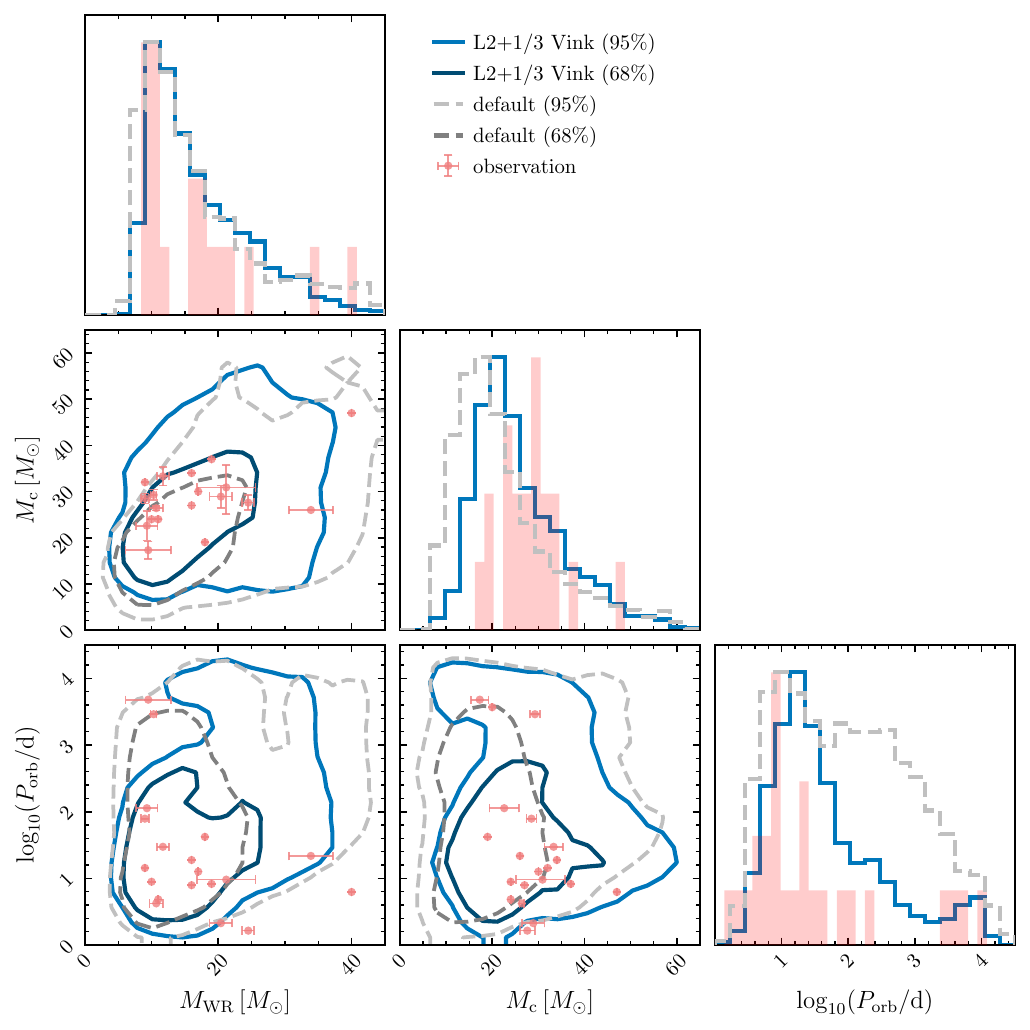}
    \caption{Time-weighted distributions of WR-star mass, companion mass, and orbital period for the predicted intrinsic WR binary population at solar metallicity, compared with observed Galactic WR binaries. Solid blue curves represent the model combining L2 mass loss with reduced Vink winds, while dashed gray curves represent the \texttt{POSYDON} default model, which adopts the standard Vink winds without L2 mass loss. Observed systems are shown as pink histograms and points with error bars.}
    \label{fig:wr}
\end{figure}

In Figure~\ref{fig:wr}, we show a corner plot of the time-weighted properties of our predicted intrinsic WR binary population at solar metallicity, in terms of the WR star mass $M_{\mathrm{WR}}$, companion mass $M_{\mathrm{c}}$, and orbital period $P_{\mathrm{orb}}$, and compare them with the observed Galactic WR binaries (the observed sample is listed in Supplementary Table 1). We show the simulation results for two sets of \texttt{MESA} binary models. The first uses the default physics adopted in \texttt{POSYDON} \texttt{MESA} grids \cite{2023ApJS..264...45F,2025ApJS..281....3A}, including the wind prescription of ref.\cite{2001A&A...369..574V} (hereafter Vink winds) without implemented L2 mass loss. We refer to it as the default model. The second combines weaker winds (1/3 Vink winds) with L2 mass loss. Our choice of 1/3 Vink winds is motivated by observational estimates of O-star mass-loss rates approximately a factor of three lower than the Vink winds \cite{2014MNRAS.439..908C,2019AJ....158...73K,2021A&A...655A..67H}, as well as theoretical predictions of mass-loss rates lower by a factor of two to three \cite{2021A&A...648A..36B,2023A&A...673A.109G}. Notably, consistent with previous studies, the default model predicts a significant contribution of intermediate- and long-period systems corresponding to case~B mass transfer. The model with reduced winds and L2 mass loss predicts that the orbital period distribution peaks at ${\sim}10$ days and declines sharply toward longer periods, consistent with observations. The long-period population is substantially suppressed because L2 mass loss either leads to unstable mass transfer or extracts a large amount of orbital angular momentum during stable mass transfer, shifting them to shorter periods. Weaker winds are essential for this effect. As shown in Extended Data Figure~\ref{fig:extended1}, L2 mass loss alone is insufficient to explain the paucity of long-period systems. Standard Vink winds remove a substantial fraction of the hydrogen-rich envelope of the primary from long-period systems before mass transfer begins, so that L2 mass loss from disk-stream interactions, which depends on the mass-transfer rate, is either not triggered or remains limited. Conversely, weaker winds alone cannot account for the paucity of long-period systems either (see Extended Data Figure~\ref{fig:extended2}), consistent with ref.\cite{2026arXiv260905398B}, indicating that L2 mass loss is a key ingredient in explaining this feature. Very wide systems with periods above a few thousand days are expected to form through self-stripping without significant binary mass transfer and are therefore unaffected by the treatment of L2 mass loss. These systems have non-negligible eccentricities, and their evolution may follow the scenario proposed in ref.\cite{2026A&A...712A.118X}. Overall, the model with weaker winds and L2 mass loss reproduces both the observed peak and the paucity of systems between ${\sim}200$ and ${\sim}2000$ days.

The two models predict similar WR-star mass distributions, which are largely set by the initial mass function of the primary stars. For the companion mass, both models predict a distribution peaking below $30\,M_{\odot}$. This preference for lower-mass companions reflects the combination of the adopted flat initial mass-ratio distribution and the initial mass function, which favors lower-mass primaries. The model with L2 mass loss predicts a smaller fraction of low-mass B-type companions than the default model. This is because, when L2 mass loss is included, mass transfer becomes unstable over a broader range of orbital periods, particularly in systems with lower-mass companions at a given mass ratio. Nevertheless, the observed O-type companions have a mass distribution centered at a higher value of ${\sim}30\,M_{\odot}$, although many of these masses, inferred from spectral types or surface gravities, are subject to substantial uncertainties \cite{2005A&A...436.1049M,2010A&A...524A..98W,2018A&A...613A..12M}. It is worth noting that our predicted distribution is intrinsic and does not account for observational selection effects. The preference for massive O-type star companions in WR binaries could be a result of selection bias. B-type companions may be difficult to identify in radial velocity surveys and are not bright enough to reveal prominent spectral features \cite{2022A&A...664A..93D,2024A&A...692A.109D}. Additionally, their weaker winds may decrease the possibility of producing X-ray and non-thermal radio signatures from wind-wind collisions \cite{2001AJ....122.3407L,2016AdSpR..58..761R}. Our study provides motivation for more sensitive searches for WR binaries and improved characterization of their companions. Determining whether WR and B star binaries are missing from current samples because of observational selection effects would provide a key constraint on mass-transfer processes or the initial conditions in massive binaries. If the current companion mass distribution reflects reality, our study may indicate that an enhanced mass accretion is required, similar to lower-mass binaries \cite{2026ApJ..1004...94X,2026MNRAS.552g1908L}. Given the uncertain selection effects, we further verify that the shift in the orbital period distribution caused by L2 mass loss persists across all companion mass ranges, indicating that this result is robust and independent of the companion masses (see Extended Data Figure~\ref{fig:extended3}, which includes only systems with companion masses above $18\,M_{\odot}$).

\subsection*{Black hole high-mass X-ray binaries}

At a later evolutionary stage, a WR star may collapse to form a BH, and the binary could evolve into a wind-fed BH-HMXB, in which the BH accretes material from the strong stellar winds of the companion. Several studies have shown that only when the companion winds carry sufficient angular momentum to form an accretion disk around the BH can they emit bright X-rays. This can explain the discrepancy between the small number of observed wind-fed BH-HMXBs and the much larger number of their progenitors (the WR and O star binaries) even though the WR phase is expected to be considerably shorter than the subsequent BH binary phase \cite{2021A&A...652A.138S,2021PASA...38...56H}. However, some tension with observations remains. In particular, the only confirmed such system in the Galaxy, Cygnus X-1, hosts both a massive BH and a massive companion, with component masses well above the peaks of the theoretically predicted distributions. Theoretical models favor lower-mass BHs of $\lesssim10-15\,M_{\odot}$ and lower-mass companions, owing in part to the initial mass function and the longer lifetimes of lower-mass stars \cite{2020ApJ...898..143S,2020A&A...638A..39L,2025A&A...693A..27X,2025A&A...704A.218X,2026arXiv260823945V}. Although a recent analysis revised the BH and companion masses downward from ${\sim}21\,M_{\odot}$ and ${\sim}40\,M_{\odot}$ \cite{2021Sci...371.1046M} to ${\sim}17.5\,M_{\odot}$ and ${\sim}30\,M_{\odot}$ \cite{2025A&A...698A..37R}, respectively, they are still far more massive than the model predictions. Ref.\cite{2025A&A...693A..27X} performed a binary population synthesis study of the formation of wind-fed BH-HMXBs using detailed models with a disk-formation criterion and found that many binaries undergo a second wind-fed HMXB phase following RLOF, which can last longer than the first before RLOF. 

\begin{figure}[htbp]
    \centering
    \includegraphics[width=1\textwidth]{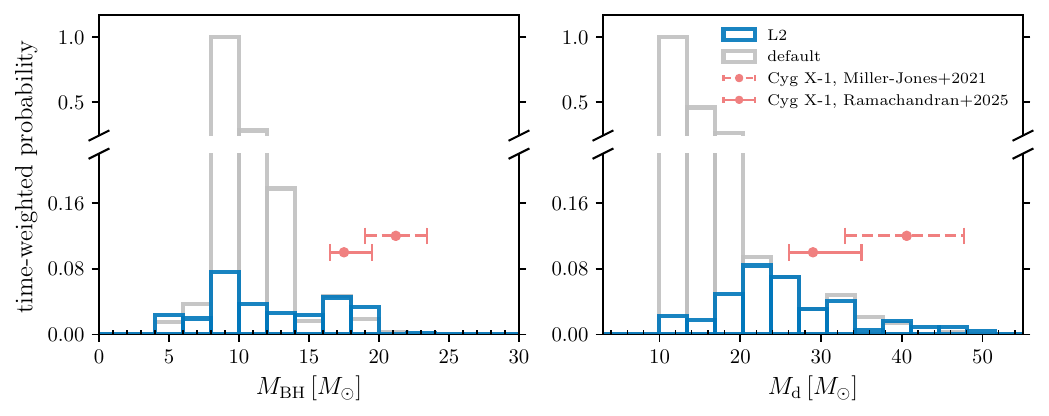}
    \caption{Time-weighted probability distributions of BH mass and donor mass for simulated wind-fed BH-HMXBs. Gray histograms show the distribution obtained using the default \texttt{POSYDON} CO-HMS grid, while blue histograms show the distribution obtained using a CO-HMS grid that includes L2 mass loss. Pink markers with error bars indicate the mass estimates and uncertainties for Cygnus X-1 from ref.\cite{2021Sci...371.1046M} (dashed) and ref.\cite{2025A&A...698A..37R} (solid).}
    \label{fig:hmxb}
\end{figure}

In Figure~\ref{fig:hmxb}, we show the time-weighted probability distributions of BH and donor star masses of wind-fed BH-HMXBs forming from stable mass transfer in our simulations. In both models, evolution from two zero-age main-sequence stars to the formation of the first BH is followed using the hydrogen-rich binary (HMS-HMS) grid that combines L2 mass loss with reduced Vink winds, our preferred prescription for reproducing the WR binary population. After the primary star collapses into a BH, the binary evolves through a detached phase. When the secondary subsequently initiates RLOF onto the BH, the evolution of the binary continues in the grid of BH accretors with hydrogen-rich companions (CO-HMS). For this phase, the first model uses the default CO-HMS grid, whereas the second model includes L2 mass loss (a model variation with reduced Vink winds is discussed in Supplementary Section~B). This controlled comparison allows us to examine how L2 mass loss in BH binaries alters the mass distributions of wind-fed BH-HMXBs. The default model (gray histogram) predicts a population dominated by low-mass BHs below ${\sim}15\,M_{\odot}$, with a peak around ${\sim}10\,M_{\odot}$, and companion stars below ${\sim}20\,M_{\odot}$. At BH formation, most companions are $\gtrsim20\,M_{\odot}$. Then, after stable mass transfer, the companion stars become partially stripped main-sequence stars that consequently populate the low-mass end of the companion distribution. Many of these systems are in the second wind-fed HMXB phase because this phase can be long-lived \cite{2025A&A...693A..27X}. When L2 mass loss is considered, the contribution of the binaries in this mass range drops sharply because for similar companion masses, systems with low-mass BHs (${\sim}10\,M_{\odot}$) are more likely to undergo unstable mass transfer and merge. As a result, both the BH and companion mass distributions become relatively flat. Meanwhile, systems with component masses comparable to those of Cygnus X-1 are unaffected. With Cygnus X-1 as the only confirmed Galactic wind-fed BH-HMXB, it is difficult to place further constraints on the simulated mass distributions. Nevertheless, there is a clear offset between its component masses and the peaks predicted by the default model, and including L2 mass loss substantially alleviates the discrepancy.

\subsection*{Discussion and Conclusions}

Stable mass transfer has gained increasing attention as a formation channel for GW sources in isolated binary evolution. It also plays a crucial role in the formation of WR and O star binaries and BH-HMXBs. Sophisticated investigations of mass transfer involving disk physics suggest that material can escape through L2 at significant mass-transfer rates, which is consistent with observations of candidate progenitors of WR and O star binaries and ultraluminous X-ray sources. We perform a joint population study of WR and O star binaries and wind-fed BH-HMXBs at solar metallicity and find that this L2 mass-loss mechanism could be a key ingredient that naturally explains observed features of both populations that are difficult to reconcile with predictions from conventional binary evolution models. \textit{First}, in binaries with two non-degenerate stars, L2 mass loss either efficiently extracts orbital angular momentum, leading to significant orbital shrinkage during stable mass transfer, or drives unstable mass transfer in long-period systems. This provides a simple explanation for the observed paucity of intermediate- and long-period WR and O star binaries. \textit{Second}, in BH binaries, L2 mass loss can lead to more frequent unstable mass transfer and make the critical mass ratio for stability depend on the accretor mass and orbital period. Low-mass BH accretors are the most affected, as mass transfer onto them becomes unstable over a wider range of orbital periods for similar companion masses. This suppresses the formation of post-RLOF BH-HMXBs with low-mass BH and companions, alleviating the tension between the model predictions and the relatively high component masses of Cygnus X-1, the only confirmed Galactic wind-fed BH-HMXB.

L2 mass loss in massive binaries has important implications for the formation of GW sources. \textit{First}, it affects the relative contributions of stable mass transfer and common envelope channels by leading to more frequent occurrence of unstable mass transfer in both star-star and compact object-star interactions. Recently, ref.\cite{2026arXiv260512858S} found that GWTC-4.0 binary black hole (BBH) data is in tension with formation channels that predict shallow power-law delay-time distributions, such as stable mass transfer channel. By limiting the contribution of this channel, L2 mass loss may help alleviate this tension. \textit{Second}, L2 mass loss changes the initial binary parameter space from which BBHs form through the stable mass transfer channel. Initially wide systems can produce BBH mergers through the stable mass transfer channel instead of undergoing common-envelope evolution, potentially yielding compact objects with different properties from those predicted by the models without L2 mass loss. Recent GW analysis also suggests that the $10\,M_{\odot}$ peak in the BBH primary mass distribution is most likely associated with the isolated binary channel \cite{2026ApJ..1005L..55R,2026arXiv260728622R,2026ApJ..1005L..54S,2026arXiv260527226T}. BHs around this peak fall within the mass range relevant to the WR stars and BH-HMXBs studied in this paper, where L2 mass loss shapes the outcome of mass transfer. Our study emphasizes that L2 mass loss arising from interactions between the accretion stream and circumstellar disks may be widespread in massive binaries and should be treated self-consistently when modeling the evolution and formation of GW sources.

\section*{Methods}
\subsection*{\texttt{MESA} setup}
We use the \texttt{POSYDON} framework to construct binary evolution models computed with \texttt{MESA} \cite{2011ApJS..192....3P,2013ApJS..208....4P,2015ApJS..220...15P,2018ApJS..234...34P,2019ApJS..243...10P} version 11701. The default model of single and binary star physics is described in \cite{2023ApJS..264...45F,2025ApJS..281....3A}. The wind prescription is based on the Dutch scheme, which includes Vink \cite{2001A&A...369..574V} line-driven winds for hot stars with effective temperatures above $11,000\,\mathrm{K}$, and de Jager \cite{1988A&AS...72..259D} for cool stars below $10,000\,\mathrm{K}$. For Wolf-Rayet stars with surface hydrogen abundances below $0.4$, we adopt the Nugis and Lamers \cite{2000A&A...360..227N} wind prescription. We also apply luminous blue variable-type winds to stars that cross the Humphreys-Davidson limit \cite{1979ApJ...232..409H}, following ref.\cite{2010ApJ...714.1217B}. 

To calculate the mass-transfer rate, we adopt the contact scheme within \texttt{MESA} for main-sequence stars and the Kolb scheme for post-main-sequence stars. For a nondegenerate accretor, accretion is limited once the star reaches critical rotation \cite{2015ApJS..220...15P}. For a BH accretor, accretion is limited by the Eddington limit. We classify mass transfer as unstable when any of the following conditions are met: the mass transfer rate exceeds a high value of $0.1\,M_{\odot}\,\mathrm{yr^{-1}}$; both stars fill their Roche lobe and at least one has left the main sequence; the donor or accretor star's radius extends beyond the spherical-equivalent radius of the equipotential surface passing through L2 (Supplementary Section~C); or, for a compact object accretor, the photon-trapping radius reaches the accretor's Roche lobe radius. 

We construct two sets of \texttt{MESA} grids, HMS-HMS and CO-HMS, incorporating L2 mass loss from disk-stream interactions. For the HMS-HMS grids, we explore the effects of L2 mass loss using three configurations: one with L2 mass loss, one with 1/3 Vink winds only without L2 mass loss, and one incorporating both. We adopt the resolution of \texttt{POSYDON} version 2 grids \cite{2025ApJS..281....3A}, with primary star mass $M_{1}$ ranging from $11.13$ to $79.96$ with a spacing of $\Delta\mathrm{log_{10}}M_{1} = 0.05$, mass ratio $q$ ranging from $0.05$ to $0.95$ in steps of $0.05$ with an additional grid at $0.99$, and orbital periods $P_{\mathrm{orb}}$ ranging from $0.1$ to $5179$ days in steps of $\Delta\mathrm{log_{10}}P_{\mathrm{orb}} = 0.14$. For the CO-HMS grid, we include L2 mass loss and compute models with both standard Vink winds and 1/3 Vink winds. The donor star ranges from $11.01$ to $68.40\,M_{\odot}$ in steps of $\Delta\log_{10}(M_{1}/M_{\odot}) \simeq 0.061$ and the BH mass ranges from $5.01$ to $30.00\,M_{\odot}$ in steps of $\Delta\log_{10}(M_{2}/M_{\odot}) \simeq 0.039$. Initial orbital periods range from $0.1$ to $2212$ days, with a logarithmic spacing of $\Delta\log_{10}(P_{\mathrm{orb}}/\mathrm{day}) \simeq 0.310$ up to $0.853$ days and $0.155$ thereafter.

To treat L2 mass loss and angular momentum loss, we calculate the L2 mass-loss fraction $f_{\mathrm{L2}}$ and assume that the escaping material carries the specific angular momentum of matter corotating at the L2 point. The coordinate from the center of the primary to L2 is estimated following \cite{2023MNRAS.519.1409L}:
\begin{equation}
x_{\mathrm{L2}} \approx 0.0756(\mathrm{log_{10}}q)^{2}+0.424\mathrm{log_{10}}q+1.699,
\end{equation}
for $0.01<q<1$. For $q>1$, we use the transformation $1-x_{\mathrm{L2}}(1/q)$, where the mass ratio is defined as the accretor-to-donor mass ratio $q=\frac{M_{2}}{M_{1}}$. When $q>1$, L2 lies behind the donor. Following ref.\cite{2023MNRAS.519.1409L}, we assume that material driven off the accretion disk can still escape through L2 after flowing around to the donor side. Alternatively, material could escape through the outer Lagrangian point behind the accretor (L3) in this case, but its potential is only slightly higher than that of L2, so the results are qualitatively unchanged. The specific angular momentum loss from L2 is then
\begin{equation}
l_{\mathrm{L2}} = (x_{\mathrm{L2}} - M_{2}/(M_{1}+M_{2}))^{2}a^{2}\Omega,
\end{equation}
where $a$ is the orbital separation and $\Omega$ is the orbital angular velocity. For the CO-HMS grid, we follow ref.\cite{2023MNRAS.519.1409L} in considering angular momentum loss through disk winds for BH accretors. These disk winds have been proposed to remove more angular momentum than the isotropic re-emission \cite{2023MNRAS.519.1409L,2024ApJ...973..168G}. The extra specific angular momentum carried away by the disk winds is given by \cite{2024ApJ...973..168G}:
\begin{equation}
l_{\mathrm{wind}} = \frac{\xi}{\xi+1/2}\sqrt{GM_{2}R_{\mathrm{d}}},
\end{equation}
where $\xi$ is the mass ejection index and $R_{\mathrm{d}}$ is the accretion disk radius within which disk winds are excited. We take $\xi=0.5$ \cite{2024ApJ...973..168G} and assume that the inner disk winds are excited within the spherization or trapping radius, $R_{\mathrm{sph}}$ \cite{1978MNRAS.184...53B},
\begin{equation}
R_{\mathrm{sph}} = \frac{(1-f_{\mathrm{L2}})\dot{M}_{1}\kappa}{4\pi c},
\end{equation}
where $\kappa$ is the opacity and $c$ is the speed of light. Disk winds and L2 mass loss both extract angular momentum from the binary, and additional angular momentum loss through disk winds potentially enhance mass transfer and facilitate triggering L2 mass loss.

\subsection*{L2 mass loss fraction}

The L2 mass-loss fraction $f_{\mathrm{L2}}$ can be obtained by solving the equation sets in ref.\cite{2023MNRAS.519.1409L}. It is a function of the mass-transfer rate $\dot{M}_{1}$, binary separation $a$, accretor mass $M_{2}$, and mass ratio $q$. We precompute $f_{\mathrm{L2}}$ and construct a lookup table spanning a range of accretor masses and mass ratios, using the same ranges of $\log_{10}\dot{M}_{1}$, from $-5.3$ to $-1.3$, and $\log_{10}a$, from $0.15$ to $3.25$, for each combination. Then, we use quadrilinear interpolation to evaluate $f_{\mathrm{L2}}$ for each \texttt{MESA} timestep (see Supplementary Section~D for a mass-averaged $f_{\mathrm{L2}}$ across our WR binary population). For query points outside the tabulated range, we adopt the value at the nearest grid boundary. Extended Data Figure~\ref{fig:interp} shows the residual maps, defined as the interpolated values minus the directly calculated value, for two sets of accretor masses and mass ratios. In the top row, we fix the accretor mass at $14\,M_{\odot}$ and test three mass ratios of $0.3$, $1.1$, and $2.3$. For each mass ratio, we interpolate between two neighboring mass ratios at $q\pm0.1$. Similarly, in the bottom row, we fix the mass ratio at $1.0$ and test three accretor masses, interpolating between neighboring masses $1\,M_{\odot}$ below and above each test value. The interpolation generally performs well at high accretor masses and mass ratios. Larger residuals occur at very low mass ratios and low accretor masses, indicating that $f_{\mathrm{L2}}$ exhibits sharper and nonlinear variations in this parameter space. These discrepancies are concentrated near the transition where $f_{\mathrm{L2}}$ rises from negligible to appreciable values over a narrow range. We therefore compute $f_{\mathrm{L2}}$ at higher resolution at lower accretor masses and mass ratios. Specifically, we choose accretor masses from $3$ to $30\,M_{\odot}$, with spacings of $1\,M_{\odot}$ between $3$ and $10\,M_{\odot}$, $2\,M_{\odot}$ between $10$ and $20\,M_{\odot}$, and $5\,M_{\odot}$ between $20$ and $30\,M_{\odot}$. The mass ratios range from $0.1$ to $3.0$, with spacings of $0.1$ between $0.1$ and $0.8$, $0.2$ between $0.8$ and $2.0$, and $0.5$ between $2.0$ and $3.0$. Moreover, low-mass accretors and extreme mass ratios are also uncommon among the target binaries considered in this study.

\subsection*{Population studies}

We use \texttt{POSYDON} v2.2.8 (branch \texttt{v2.2.8-DTmodified}) to conduct our population synthesis study. The primary mass ranges from $10-120\,M_{\odot}$ following the initial mass function of Kroupa \cite{2001MNRAS.322..231K}, and the secondary ranges from $7-120\,M_{\odot}$. We assume a flat initial mass-ratio distribution and a log-uniform initial orbital-separation distribution. This is motivated by evidence that the steeper period distribution previously inferred for massive binaries is sensitive to the adopted lower period limit \cite{2017A&A...598A..84A}, while recent observations favor flatter distributions and reveal no significant metallicity dependence \cite{2014ApJS..213...34K,2025NatAs...9.1337S}. For each population, we run $10^{5}$ binaries using the nearest-neighbor scheme in \texttt{POSYDON} to track the detailed evolutionary history of the WR star binaries and BH-HMXBs.

To identify WR stars in our population, we select stars with a surface hydrogen mass fraction below $0.4$, a high luminosity of $\mathrm{log}_{10}(L/L_{\odot})>5$, and a high effective temperature of $T_{\mathrm{eff}}>10^{4}\,\mathrm{K}$ \cite{2016ApJ...833..108S}. In addition, to account for the optically thick winds of WR stars, we compute the wind optical depth $\tau$ following ref.\cite{2022A&A...661A..60A} and classify a stripped star as a WR star when $\tau>1$ \cite{2026ApJ..1012..122K}. We select all detached binaries with a WR primary and a main-sequence secondary for our WR binary sample. Assuming a constant star formation rate, the number of systems observed in a given evolutionary phase is proportional to the time spent in that phase. We therefore weight each system by the duration of its WR binary phase.

Regarding BH formation, we use the prescription of Patton \& Sukhbold \cite{2020MNRAS.499.2803P} to determine the masses of newly formed BHs. Motivated by ref.\cite{2025A&A...700A..20M}, we assume that stars with carbon-oxygen core masses between $8.4-15.4\,M_{\odot}$ have a $15\%$ probability of forming a BH and otherwise form a neutron star. The BH kick velocity is calculated following the prescription from \cite{2025ApJ...989L...8D} scaled by the BH mass. We assume orbital circularization after RLOF. To identify wind-fed BH-HMXB systems, we require binaries to satisfy both the disk-formation criteria proposed in ref.\cite{2021A&A...652A.138S} and ref.\cite{2021PASA...38...56H}. Similarly, the BH-HMXB distributions are weighted by the time each system spends in the BH-HMXB phase. Ref.\cite{2021PASA...38...56H} suggested that an accretion disk can form when the donor star nearly fills its Roche lobe. In their model, the specific angular momentum of material crossing the accretion radius becomes sufficient for disk formation once the Roche lobe filling factor exceeds $0.8-0.9$, where the force multiplier parameter $\alpha$ has a significant impact. They considered two values, $\alpha=0.5,0.6$, and showed that the higher $\alpha$ requires a larger Roche lobe filling factor for the transition to high specific angular momentum, while the specific angular momentum attained can be an order of magnitude lower than for $\alpha=0.5$. During the first wind-fed HMXB phase, most donor stars have relatively low temperatures of $20$–$24\,\mathrm{kK}$. We therefore adopt $\alpha=0.5$ as ref.\cite{2014A&A...564A..70K} reported a relatively low $\alpha\sim0.4-0.5$ in this temperature range. During the second phase, the donors are partially stripped and have higher effective temperatures above $25\,\mathrm{kK}$. We adopt $\alpha=0.6$ in this case \cite{2014A&A...564A..70K,2022A&A...661A..51G}. For $\alpha=0.5$, we estimate the specific angular momentum of the captured wind using equation~(24) of ref.\cite{2021PASA...38...56H} and compare it with the value required for disk formation around a non-rotating BH. This gives an approximate Roche lobe filling factor of $\gtrsim0.9$ for disk formation. For $\alpha=0.6$, the same estimate yields a more stringent threshold of $\gtrsim0.97$. Because the range of Roche lobe filling factors that allows disk formation is narrow, even a small eccentricity can cause the disk-formation condition to be temporarily violated near apastron or the star to overflow its Roche lobe near periastron. Cygnus X-1 and the two confirmed extragalactic wind-fed HMXBs are persistent sources with very low eccentricities (Cygnus X-1, $e = 0.0189^{+0.028}_{-0.026}$ \cite{2021Sci...371.1046M} ; M33 X-7, $e = 0.0185 \pm{0.0077}$ \cite{2007Natur.449..872O}; LMC X-1, $e = 0.0256\pm{ 0.0066}$ \cite{2009ApJ...697..573O}). We therefore restrict our BH-HMXB sample to time steps with eccentricity below $0.03$. The disk formation criterion of ref.\cite{2021PASA...38...56H} was derived for circular orbits with a tidally synchronized donor star and its application to eccentric binaries is therefore approximate. For $e < 0.03$, however, the Roche-lobe filling factor varies by only $\lesssim 3$ per cent over an orbit, smaller than the width of the window, suggesting that the circular criterion remains a reasonable first approximation. A dedicated study of disk formation in eccentric orbits is needed to improve our understanding of wind-fed BH-HMXB populations.

\subsection*{Uncertainties in L2 mass loss}
We include the L2 mass loss driven by disk--stream interaction in detailed \texttt{MESA} simulations based on the calculation of ref.\cite{2023MNRAS.519.1409L}. The fraction of L2 mass loss is calculated using a simplified analytical disk model. The adopted disk model might not fully capture the complex structure of the disk in reality. Nevertheless, subsequent hydrodynamical simulations also find mass loss through L2, supporting the underlying physical mechanism despite uncertainties in its quantitative description. One uncertainty concerns the effective disk radius $R_{\mathrm{d,eff}}$ used to calculate L2 mass loss. Ref.\cite{2023MNRAS.519.1409L} argued that most of the disk mass is concentrated within the circularization radius, $R_{\mathrm{c}}$, and adopted this as the characteristic disk radius. In reality, viscous spreading can extend the disk outward toward the tidal truncation radius. How deeply the incoming stream penetrates the disk, and hence the effective radius relevant to L2 mass loss, remains uncertain. When the accretor radius exceeds $R_{\mathrm{c}}$, direct impact accretion is expected, and the original calculation for L2 mass loss is no longer directly applicable. Nevertheless, we do not expect L2 mass loss to vanish abruptly during rapid mass transfer as the system transitions from disk accretion to direct impact accretion. Previous studies have argued that a decretion disk can form around a near-critically rotating accretor star in the direct-impact regime and play a crucial role in explaining the high accretion efficiencies inferred for those binaries \cite{2013A&A...557A..40D, 2026ApJ..1004...94X,2026MNRAS.552g1908L}. In the case of direct impact accretion, we evaluate L2 mass loss at a larger radius: $50\% R_{\mathrm{RL,a}}$, where $R_{\mathrm{RL,a}}$ is the accretor's Roche lobe radius (Supplementary Section~E). This simplified treatment introduces an uncertainty in our model. Nevertheless, we do not expect it to fundamentally alter our conclusions because the change in disk radius have limited effects on the L2 mass-loss fraction, so that the outcome of mass transfer for most of these binaries is unchanged.

At extremely high mass-transfer rates, the material lost through L2 may not reach corotation with the orbit, in which case it would carry away less specific angular momentum than assumed in our model. The extent of this reduction remains uncertain. Notably, the simulations of ref.\cite{2026PASP..138c4206S} find that the outflow carries specific angular momentum only slightly lower than that of matter corotating at L2. 
Moreover, substantial mass loss through L2 could form a circumbinary disk, which may extract additional orbital angular momentum and shrink the orbit after the rapid mass-transfer phase. The efficiency and timescale of angular momentum extraction by the circumbinary disk remain uncertain. We do not explicitly model orbital evolution driven by circumbinary disks in this study. We expect that this additional angular momentum loss could strengthen our interpretation of the role of L2 mass loss in producing short-period WR binaries and shaping the BH mass distribution in HMXBs. In addition, circumbinary disks could also be responsible for the observed eccentricities in some WR binaries, as proposed for other evolved binaries \cite{1991ApJ...370L..35A,2013A&A...551A..50D}. 

\section*{Code and Data Availability}
The \texttt{POSYDON} code is publicly available at \url{https://github.com/POSYDON-code/POSYDON/}. 
The \texttt{MESA} inlists are available at \url{https://github.com/POSYDON-code/POSYDON-MESA-INLISTS/tree/ZepeiX_L2loss_wind}. The \texttt{MESA} grids, \texttt{POSYDON} population data, and other data files needed to reproduce our results will be made publicly available upon acceptance of the manuscript.

\section*{Acknowledgment}
We thank Tassos Fragos, Eirini Kasdagli, Wenbin Lu, and Jim Fuller for helpful discussion. Z.X. thanks Ryosuke Hirai for kindly providing their numerical data. This work is supported by the Gordon and Betty Moore Foundation (grant awards GBMF8477 and GBMF12341) and the Swiss National Science Foundation (grant awards CRSII5\_213497). V.K. was partially supported through the D. I. Linzer Distinguished University Professorship fund. This research was supported in part through the computational resources and staff contributions provided for the Quest high performance computing facility at Northwestern University, which is jointly supported by the Office of the Provost, the Office for Research, and Northwestern University Information Technology.

\clearpage

% Start independent Extended Data figure numbering
\setcounter{figure}{0}
\renewcommand{\figurename}{Extended Data Figure}
\renewcommand{\theHfigure}{extended.\arabic{figure}}

\begin{figure}[p]
    \centering
    \includegraphics[width=\textwidth]{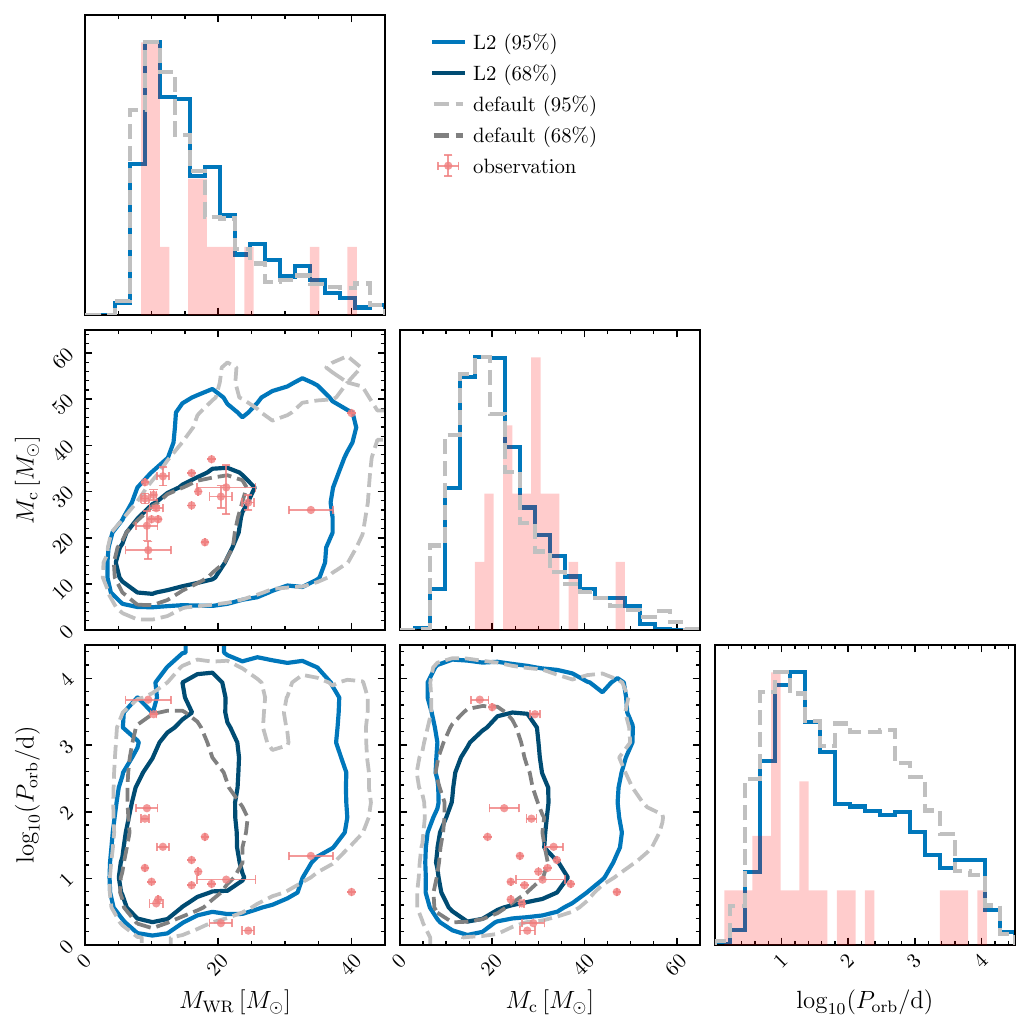}
    \caption{
    Time-weighted distributions of WR-star mass, companion mass, and orbital period for the predicted intrinsic WR binary population at solar metallicity, compared with observed Galactic WR binaries. The dashed gray curves represent the \texttt{POSYDON} default model, which adopts the Vink wind without L2 mass loss. The solid blue curves represent the model with the Vink wind and L2 mass loss. Observed systems are shown as pink histograms and points with error bars.}
    \label{fig:extended1}
\end{figure}

\begin{figure}[p]
    \centering
    \includegraphics[width=\textwidth]{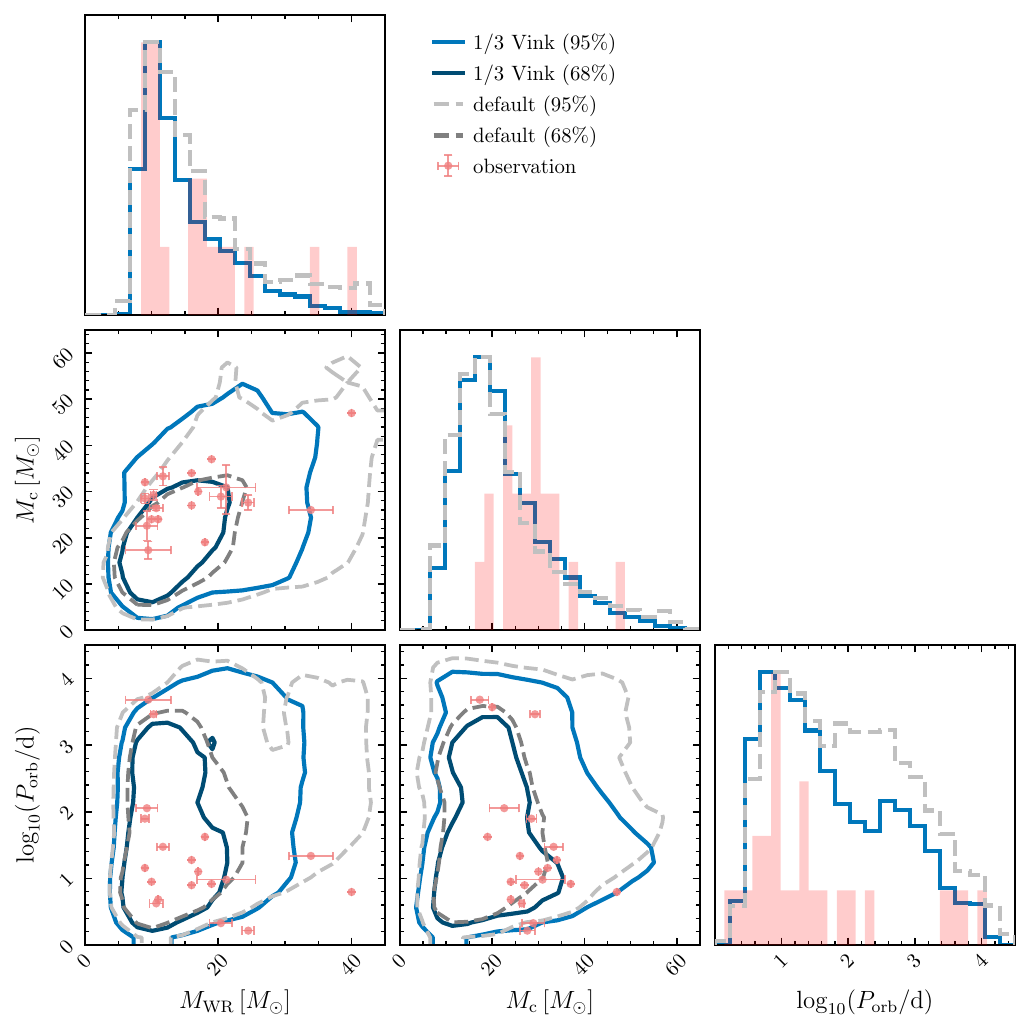}
    \caption{
    Time-weighted distributions of WR-star mass, companion mass, and orbital period for the predicted intrinsic WR binary population at solar metallicity, compared with observed Galactic WR binaries. The dashed gray curves represent the \texttt{POSYDON} default model, which adopts the Vink wind without L2 mass loss. The solid blue curves represent the model with reduced Vink winds. Observed systems are shown as pink histograms and points with error bars.}
    \label{fig:extended2}
\end{figure}

\begin{figure}[p]
    \centering
    \includegraphics[width=\textwidth]{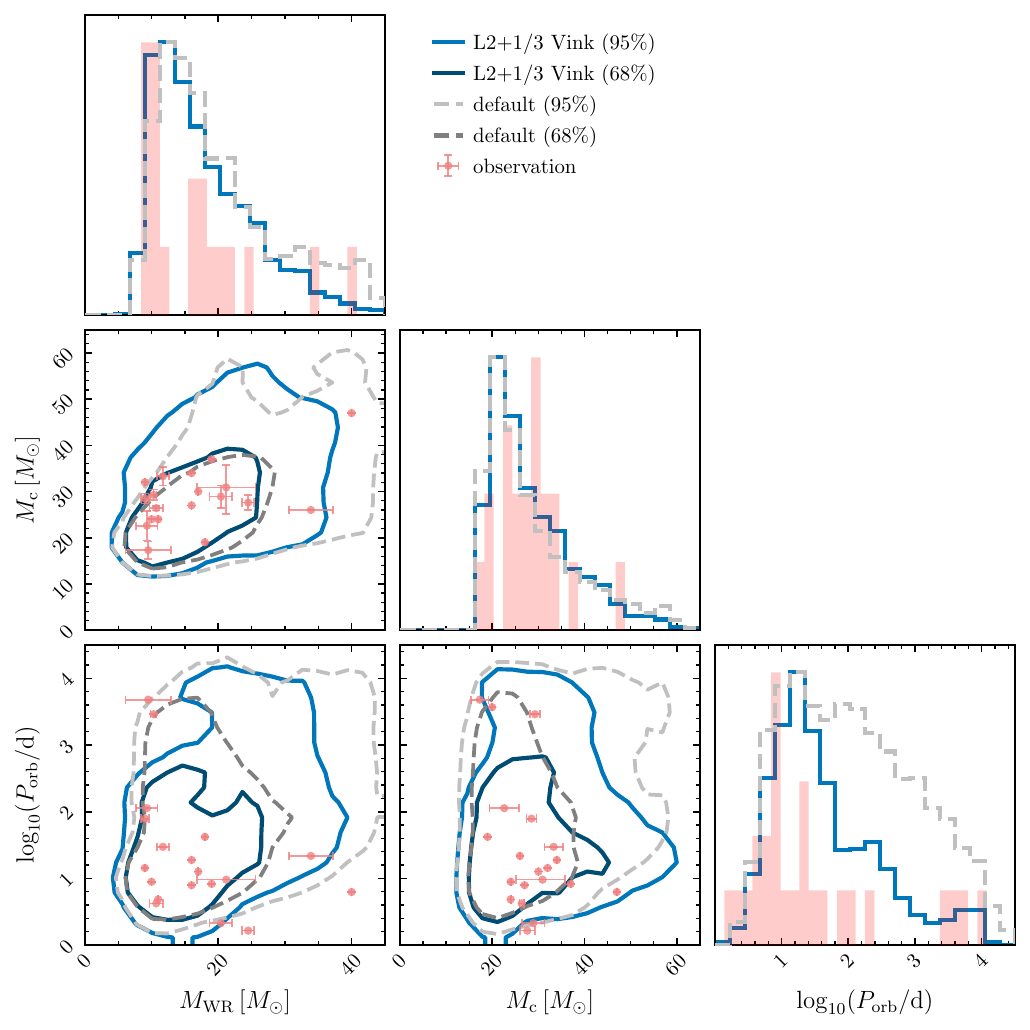}
    \caption{
    Time-weighted distributions of WR-star mass, companion mass, and orbital period for the predicted intrinsic WR binary population at solar metallicity, restricted to systems with companion masses above $18\,M_{\odot}$. Solid blue curves represent the model combining L2 mass loss with reduced Vink winds, while dashed gray curves represent the \texttt{POSYDON} default model, which adopts the Vink wind without L2 mass loss. Observed systems are shown as pink histograms and points with error bars.}
    \label{fig:extended3}
\end{figure}

\begin{figure}[htbp]
    \centering
    \includegraphics[width=1\textwidth]{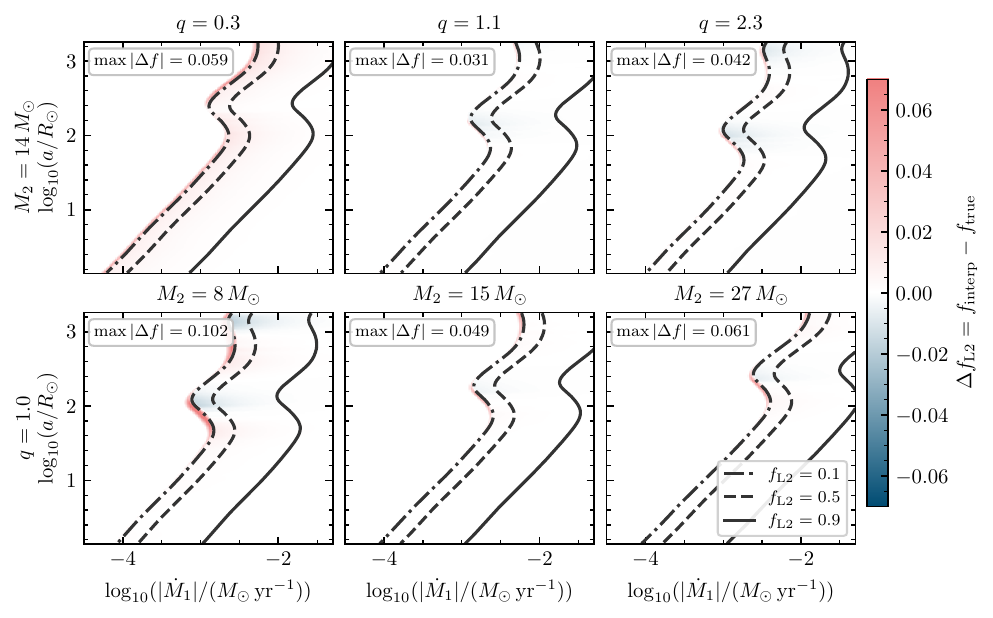}
    \caption{Interpolation residuals $\Delta f_{\mathrm{L2}}=f_{\mathrm{interp}}-f_{\mathrm{true}}$ as functions of mass-transfer rate $\mathrm{log_{10}}|\dot{M}_{1}|$ and orbital separation $\mathrm{log_{10}}a$, where $f_{\mathrm{true}}$ denotes the directly calculated value. The top row fixes the accretor mass at $M_{2}=14\,M_{\odot}$ and tests mass ratios $q=0.3$, $1.1$, and $2.3$, interpolating between values calculated at $q\pm0.1$. The bottom row fixes $q=1.0$ and tests accretor masses $M_{2}=8$, $15$, and $27\,M_{\odot}$, interpolating between values calculated at $M_{2}\pm1\,M_{\odot}$. Black dash-dotted, dashed, and solid curves represent lines of constant $f_{\mathrm{L2}}$ at $0.1$, $0.5$, and $0.9$, respectively. The maximum absolute residual is reported in each panel.}
    \label{fig:interp}
\end{figure}

\clearpage
\section*{Supplementary material}
\appendix
\renewcommand{\figurename}{Supplementary Figure}
\renewcommand{\theHfigure}{supp.\arabic{figure}}
\setcounter{figure}{0}

\section{Observed Wolf-Rayet and O star binaries}
We list the orbital periods and component masses of the WR and O star binaries used in this study in Supplementary Table ~\ref{tab:wr_systems}. All systems are taken from the catalog of ref.\cite{2026ApJS..286...13V} and ref.\cite{2020A&A...636A..99V}.
\renewcommand{\tablename}{Supplementary Table}
\begin{table}[h]
\caption{Orbital periods and component masses of Galactic WR and O star binaries}
\label{tab:wr_systems}
\begin{tabular*}{\textwidth}{@{\extracolsep\fill}lcccc}
\toprule
System & $P_{\mathrm{orb}}$ (days) & $M_{\mathrm{O}}$ ($M_{\odot}$) & $M_{\mathrm{WR}}$ ($M_{\odot}$) & Ref. \\
\midrule
WR 9   & $14.305$ & $32$ & $9$ & {\citenum{2001NewAR..45..135V}} \\
WR 11  & $78.53 \pm 0.01$ & $28.5 \pm 1.1$ & $9.0 \pm 0.6$ & {\citenum{2007MNRAS.377..415N}} \\
WR 19  & $3{,}689 \pm 37$ & $20$ & -- & {\citenum{2009MNRAS.395.2221W}} \\
WR 21  & $8.2546 \pm 0.0001$ & $37$ & $19$ & {\citenum{2001NewAR..45..135V}} \\
WR 29  & $3.16415 \pm 0.00001$ & -- & -- & {\citenum{2009A&A...506.1269G}} \\
WR 30  & $18.82$ & $34$ & $16$ & {\citenum{2001NewAR..45..135V}} \\
WR 31  & $4.830657 \pm 0.000013$ & $24$ & $11$ & {\citenum{2020A&A...636A..99V}} \\
WR 35a & $41.898 \pm 0.009$ & $19$ & $18$ & {\citenum{2020A&A...636A..99V}} \\
WR 42  & $7.886 \pm 0.003$ & $27$ & $16$ & {\citenum{2020A&A...636A..99V}} \\
WR 47  & $6.2393 \pm 0.0001$ & $47$ & $40$ & {\citenum{2020A&A...636A..99V}} \\
WR 48  & $19.1375 \pm 0.0025$ & -- & -- & {\citenum{2021MNRAS.506.4465L}} \\
WR 62a & $9.1447 \pm 0.0001$ & -- & -- & {\citenum{2013A&A...552A..22C}} \\
WR 68a & $5.2207 \pm 0.0005$ & -- & -- & {\citenum{2015A&A...581A..49C}} \\
WR 79  & $8.8908 \pm 0.0005$ & $24$ & $10$ & {\citenum{2020A&A...636A..99V}} \\
WR 97  & $12.595 \pm 0.002$ & $30$ & $17$ & {\citenum{2020A&A...636A..99V}} \\
WR 104 & $241.54 \pm 0.14$ & -- & -- & {\citenum{2024MNRAS.534.2184H}} \\
WR 113 & $29.707 \pm 0.001$ & $33.3 \pm 2.0$ & $11.7 \pm 0.9$ & {\citenum{2018MNRAS.474.2987H}} \\ % CHECK period
WR 125 & $10{,}272^{+37}_{-18}$ & -- & -- & {\citenum{2024ApJ...969..140R}} \\
WR 127 & $9.555 \pm 0.001$ & $30.9^{+4.8}_{-5.8}$ & $21.2 \pm 4.4$ & {\citenum{2024A&A...683L..17S}} \\
WR 133 & $112.780 \pm 0.036$ & $22.6 \pm 3.2$ & $9.3 \pm 1.6$ & {\citenum{2021ApJ...908L...3R}} \\
WR 137 & $4{,}783 \pm 12$ & $17.3 \pm 1.9$ & $9.5 \pm 3.4$ & {\citenum{2024ApJ...977...78R}} \\
WR 139 & $4.21245 \pm 0.00001$ & $26.4 \pm 0.5$ & $10.7 \pm 1.0$ & {\citenum{2023MNRAS.526.4529S}} \\ % CHECK period
WR 140 & $2{,}895.00 \pm 0.29$ & $29.27 \pm 1.14$ & $10.31 \pm 0.45$ & {\citenum{2021MNRAS.504.5221T}} \\
WR 141 & $21.6895 \pm 0.0003$ & $26$ & $33.9 \pm 3.3$ & {\citenum{2020A&A...636A..99V}} \\ % CHECK M1/M2 order
WR 151 & $2.12687$ & $28.9 \pm 2.4$ & $20.4 \pm 1.7$ & {\citenum{2006ApJ...640..995V}} \\
WR 155 & $1.6412436$ & $27.6 \pm 1.6$ & $24.5 \pm 0.9$ & {\citenum{2001NewAR..45..135V}} \\
\end{tabular*}
\end{table}
\section{Reduced Vink winds in the grid of black holes with hydrogen-rich companions}
\begin{figure}[htbp]
    \centering
    \includegraphics[width=1\textwidth]{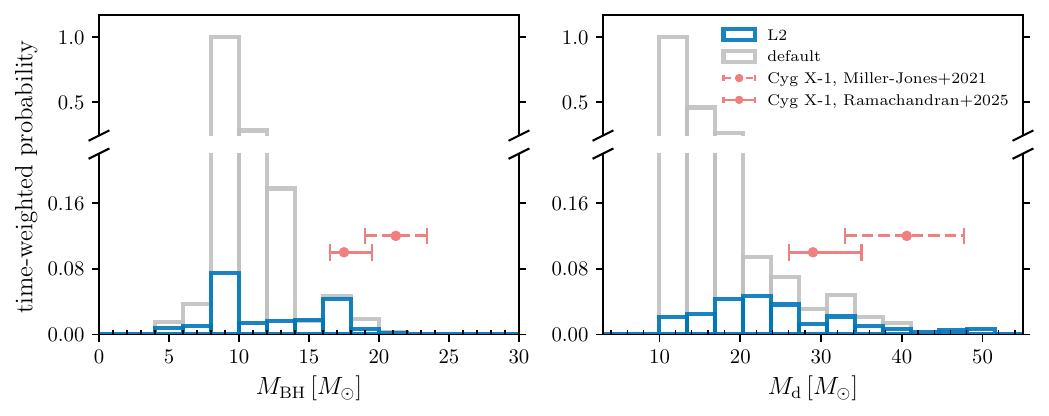}
    \caption{Time-weighted probability distributions of BH mass and donor mass for simulated wind-fed BH-HMXBs. Gray histograms show the distribution obtained using the default \texttt{POSYDON} CO-HMS grid, while blue histograms show the distribution obtained using a CO-HMS grid that includes L2 mass loss and 1/3 Vink winds. Pink markers with error bars indicate the mass estimates and uncertainties for Cygnus X-1 from ref.\cite{2021Sci...371.1046M} (dashed) and ref.\cite{2025A&A...698A..37R} (solid).}
    \label{fig:hmxblowvink}
\end{figure}

In \texttt{POSYDON} simulations, wind-fed HMXB phases can occur both in the detached step, where the companion is matched to a single-star model, and in the CO-HMS step, where the binary is matched to a \texttt{MESA} model in the CO-HMS grid. Since the single-star models adopt standard Vink winds, we do not include reduced Vink winds in the CO-HMS grid used in the population study of wind-fed HMXBs for consistency between the two steps. Moreover, the binary evolution is interrupted at BH formation to apply natal kicks. Ref.\cite{2026NatAs.tmp..231X} showed that self-consistent evolution without interruption is necessary to obtain the correct chemical structure of the mass gainer. Our modeling of the companion stars after BH formation is therefore simplified. Nevertheless, we compute a test population with both L2 mass loss and reduced Vink winds in the CO-HMS grid. Supplementary Figure~\ref{fig:hmxblowvink} shows the time-weighted probability distributions of BH and donor star masses of wind-fed BH-HMXBs for the default model and the model with L2 mass loss and reduced Vink winds. Compared with the model with L2 mass loss and standard Vink winds, the model with L2 mass loss and reduced Vink winds predicts similar flat BH and companion star mass distribution. Reduced Vink winds generally lead to higher companion masses at the onset of RLOF, resulting in more frequent unstable mass transfer and therefore fewer post-RLOF wind-fed HMXBs. Our main conclusions thus remain unchanged.

\section{Outer Lagrangian point overflow}
L2 overflow originating from significant expansion of a component star is a different mechanism from the disk-stream interaction induced L2 mass loss investigated in this study. Ref\cite{2021A&A...650A.107M} showed that L2 overflow does not necessarily lead to unstable mass transfer. We find that L2 overflow is usually associated with high mass-transfer rates that can also trigger the disk-stream interaction induced L2 mass loss. The mass-transfer stability of these binaries therefore remains uncertain. Since our models do not include a self-consistent treatment of L2 overflow, we retain the default \texttt{POSYDON} criterion that treats it as a condition for unstable mass transfer.

\section{Mass-averaged L2 mass-loss fraction}
\begin{figure}[htbp]
    \centering
    \includegraphics[width=0.8\textwidth]{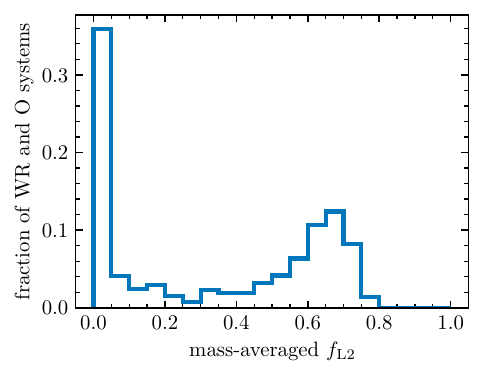}
    \caption{Distribution of the mass-averaged L2 mass-loss fraction, $f_{\mathrm{L2}}$, for WR and O star binaries in the L2+1/3 Vink model, weighted by the time each system spends in the WR binary phase.}
    \label{fig:mass_average_fl2}
\end{figure}

To quantify the typical amount of mass lost through L2, we compute a mass-averaged $f_{\mathrm{L2}}$ for our preferred WR and O star binary population, which is defined as the total mass lost through L2 divided by the total mass transferred. Supplementary Figure~\ref{fig:mass_average_fl2} shows its distribution for the model combining L2 mass loss and reduced Vink winds, weighted by the duration of WR binary phase. Systems with little or no L2 mass loss are those in which the mass-transfer rate stays low or no mass transfer occurs. These systems include case~A systems, or massive primaries that lose most of their envelope through winds before RLOF. In systems with strong L2 mass loss, typically ${\sim}60$–$70\%$ of the transferred mass leaves through L2.

\section{Modifications to L2 mass-loss fraction calculation}
\begin{figure}[htbp]
    \centering
    \includegraphics[width=0.8\textwidth]{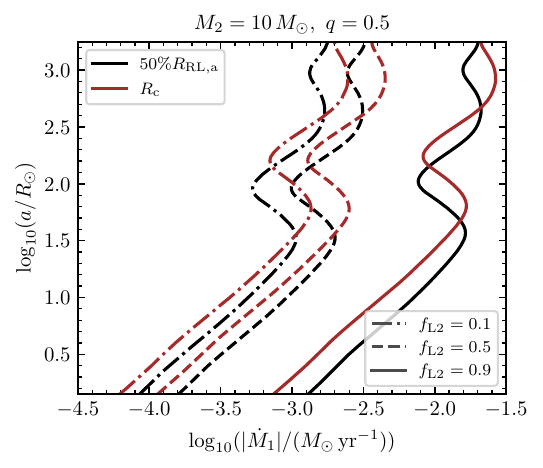}
    \caption{Contours of constant L2 mass-loss fraction ($f_{\rm L2} = 0.1$, $0.5$, $0.9$; dash-dotted, dashed and solid lines) in the plane of mass-transfer rate $\mathrm{log_{10}}|\dot{M}_{1}|$ and orbital separation $\mathrm{log_{10}}a$, for $M_2 = 10\,M_{\odot}$ and $q = 0.5$. Red and black lines show the results for an effective disk radius equal to the circularization radius $R_{\mathrm c}$ and to $50\%$ of the accretor's Roche-lobe radius, respectively.}
    \label{fig:fl2}
\end{figure}

To allow the disk effective radius $R_{\mathrm{d,eff}}$ to exceed the circularization radius when calculating the L2 mass-loss fraction $f_{\mathrm{L2}}$, we made two modifications to the original model of ref.\cite{2023MNRAS.519.1409L}. First, the potential energy at $R_{\mathrm{d,eff}}$ is computed from the full Roche effective potential without dropping the term $\mathcal{O}\left(\frac{R_d^2}{a^2}\right)$. Second, we replace the inertial-frame Bernoulli energy cap with the rotating‑frame (Jacobi) Bernoulli one throughout the calculation. The energy cap in ref.\cite{2023MNRAS.519.1409L} was calculated in the inertial frame. The kinetic energy of the disk material orbiting at the local Keplerian speed at $R_{\mathrm{d,eff}}$ is $\frac{1}{2}~{GM_{a}/R_{\mathrm{d,eff}}}$. This is appropriate when $R_{\mathrm{d,eff}}/a$ is small. When $R_{\mathrm{d,eff}}/a$ is non-negligible, in the co-rotating frame, the same material has reduced azimuthal speed and the kinetic energy becomes $(K^{2}/2){GM_{a}/R_{\mathrm{d,eff}}}$, where $K = 1-\Omega_{\mathrm{orb}}/\Omega_{\mathrm{K}}(R_{\mathrm{d,eff}})$. Supplementary Figure~\ref{fig:fl2} compares $f_{\rm L2}$ computed with $R_{\mathrm{d,eff}} = R_{\mathrm{c}}$ and with $R_{\mathrm{d,eff}} = 50\%\,R_{\mathrm{RL,a}}$, showing that the adopted effective disk radius does not substantially change the L2 mass-loss fraction.

\end{document}